%% file: neurips_2026.tex
\documentclass{article}

\usepackage[dblblindworkshop, final]{neurips_2026}
\setcitestyle{semicolon}
\workshoptitle{AI-Native Academia: Authorship, Peer Review, and Conference Governance under AI}

\usepackage{iftex}
\ifPDFTeX
  \usepackage[utf8]{inputenc}
  \usepackage[T1]{fontenc}
\fi
\usepackage{amsmath}
\usepackage{amssymb}
\usepackage{amsthm}
\usepackage{microtype}
\usepackage{graphicx}
\usepackage{tikz}
\usetikzlibrary{arrows.meta}
\definecolor{reviewink}{HTML}{30274D}
\definecolor{reviewlink}{HTML}{6041A5}
\definecolor{reviewdraft}{HTML}{AC4E12}
\definecolor{reviewrule}{HTML}{C4C0D1}
\newcommand{\catalexscreen}[2]{%
  \begin{tikzpicture}[x=.30859375bp,y=-.30859375bp,inner sep=0pt,outer sep=0pt,
    focus/.style={draw=reviewlink,line width=.75bp,rounded corners=1.2bp},
    marker/.style={circle,fill=reviewlink,text=white,minimum size=10bp,
                   font=\sffamily\bfseries\scriptsize}]
    \node[anchor=north west] (screen) at (0,0)
      {#1};
    \draw[reviewrule,line width=.4bp] (screen.north west) rectangle (screen.south east);
    #2
  \end{tikzpicture}%
}
\usepackage{float}
\usepackage{booktabs}
\usepackage{array}
\usepackage{tabularx}
\PassOptionsToPackage{hyphens}{url}
\usepackage{hyperref}
\hypersetup{hidelinks,
  pdftitle={Sustaining Peer Review in AI-Native Academia: A Dynamic Model and Three-Layer Architecture},
  pdfauthor={Sihang (Nagi) Zhao, Yuanhe Guo, Hongyi Wen}}
\usepackage{url}

\theoremstyle{definition}
\newtheorem{assumption}{Assumption}
\theoremstyle{plain}
\newtheorem{proposition}{Proposition}

\newcommand{\Margin}{\mathcal{M}}

\title{Sustaining Peer Review in AI-Native Academia:\\A Dynamic Model and Three-Layer Architecture}
\author{%
  Sihang (Nagi) Zhao\textsuperscript{1}\qquad
  Yuanhe Guo\textsuperscript{1}\qquad
  Hongyi Wen\textsuperscript{2}\thanks{Correspondence to <hw3242@nyu.edu>} \\[2pt]
  \textsuperscript{1}Department of Computer Science, New York University\\
  \textsuperscript{2}Department of Computer Science, New York University Shanghai\\
  \texttt{sz3707@nyu.edu}\qquad \texttt{yg2709@nyu.com}\qquad \texttt{hw3242@nyu.edu} \\
}

\begin{document}

\maketitle

\begin{abstract}
    Like other forms of \textit{learning by doing}, peer review draws on existing expertise while providing opportunities to develop it. AI assistance may increase review throughput; at the same time, it changes how much reviewers learn from doing them. We develop a dynamic model in which submission demand and reviewer expertise coevolve. The model identifies conditions under which effective reviewer capacity keeps pace with growing demand or falls behind. It also demonstrates that increased review throughput need not lead to greater expertise accumulation if learning per review declines sufficiently.
    These findings motivate a three-layer architecture for AI-native peer review: automated reference and artifact checks, human--AI deliberation, and scholarly credit beyond conference acceptance. In Catalex's open-source Reviewer mode, reviewers draft each section before asking the assistant to check it against the paper. We propose a study to measure review quality, time spent reviewing, and subsequent independent reviewing performance. We invite contributions to Catalex and participation in large-scale trials.

\end{abstract}

\section{Introduction}
\label{sec:intro}

AI is lowering the cost of producing plausible research artifacts; however, the cost of checking scientific claims remains high~\citep{engineering2026science}. The resulting pressure is visible at major AI venues. NeurIPS main-track submissions rose from 9,467 in 2020 to 21,575 in 2025, and the program chairs reported that recruitment at this scale increased the chance that papers were handled by less experienced reviewers, area chairs, and senior area chairs~\citep{neurips2025reflections}. Review text itself has changed alongside this growth: corpus-level estimates suggest that 6.5--16.9\% of review text at several recent ML and NLP venues was substantially modified by LLMs, with higher estimated use near deadlines~\citep{liang2024monitoring}. Venue responses include submission caps, mandatory reviewing, and desk rejection for verifiable violations~\citep{cvpr2025changes,neurips2025responsible,iclr2026llmpolicy}, as well as structured AI feedback on draft reviews~\citep{thakkar2026large} and a labeled AI-written review for every main-track paper that entered full review in the AAAI-26 pilot~\citep{biswas2026aaai}.

These interventions may address workload and review quality within the current cycle. However, their effects on the community's future supply of qualified reviewers deserve equal attention. Researchers develop scientific judgment through practice, feedback, and calibration, and reviewing is plausibly one source of that development. A workflow that saves time today may also change what reviewers learn and how well they judge new work in later cycles.

Two mechanisms connect current pressure to future capacity. On the demand side, an additional submission offers a private chance of acceptance while imposing verification costs on the community. We call this gap the \emph{submission externality}; automated paper generation makes its extreme form inexpensive~\citep{shan2026denominator}. On the supply side, review workflows can support or displace the practice through which expertise develops. Recent proposals emphasize reviewer development and warn of deskilling under AI assistance~\citep{yun2026position}. We make this concern an explicit evaluation target: reviewers' delayed, unaided performance on new manuscripts.

We model \emph{effective reviewer capital} as an expertise-adjusted stock of capable reviewers. Its evolution depends on recruitment, attrition, and the developmental effects of reviewing, while workflow efficiency determines how much service that stock supplies in a cycle. This distinction connects three intervention targets: the demand reaching human reviewers, the development of reviewer capability, and the growth of submission demand. We organize these targets into automated admissibility checks, human--AI deliberation, and scholarly credit beyond conference acceptance.

The paper makes three contributions. First, we introduce a discrete-time model of reviewer capital and characterize a sustainability threshold and a throughput--development trade-off. Second, we connect the model to a three-layer intervention framework for review workload, reviewer development, and submission incentives. Third, we propose delayed unaided transfer as an evaluation target. We implement Human--AI Deliberation (\textit{HAD}) in Catalex's Reviewer mode\footnote{Catalex is available at \href{https://catalex-app.github.io/}{catalex-app.github.io}, with source code at \href{https://github.com/Catalex-app/Catalex}{github.com/Catalex-app/Catalex}.} and design a study to examine how assistance affects both current reviews and subsequent independent judgment.

\section{Background and Positioning}
\label{sec:related}

\paragraph{Peer review under load.}
Previous work on peer-review capacity has quantified the distribution and cost of reviewer labor~\citep{kovanis2016global,aczel2021billion}. Conference policies such as reciprocal reviewing, desk rejection, and submission limits seek to balance submission demand against available reviewer capacity within a review cycle~\citep{cvpr2025changes,neurips2025responsible,iclr2026llmpolicy}. Verification-first analyses examine the consequences of claim growth outpacing verification capacity~\citep{you2026verification}. We therefore model reviewing as both an immediate use of reviewer capacity and a potential source of future capacity.

\paragraph{AI assistance and reviewer development.}
Studies of AI-assisted peer review examine review informativeness and engagement~\citep{thakkar2026large}, novice coverage and reflection~\citep{reviewflow2024}, and associations with scores and acceptance~\citep{russo2025lottery}. LLM mentoring proposals emphasize reviewer development~\citep{yun2026position}, while Human--AI Deliberation supports in-task judgment through structured exchanges~\citep{ma2025deliberation}. We extend this focus to reviewers' subsequent ability to evaluate new manuscripts without AI assistance.

Learning by doing and classroom peer assessment suggest that evaluating others' work can develop expertise~\citep{arrow1962economic,lundstrom2009give,cho2011learning}, although evidence from scientific-reviewer training remains limited~\citep{hesselberg2023reviewer}. Outside peer review, AI assistance can improve immediate performance while impairing later unaided performance, with outcomes depending on workflow design~\citep{bastani2025generative,wu2026ai}. Cognitive-forcing interventions and epistemic-transfer research further motivate preserving independent judgment and evaluating performance after assistance is removed~\citep{bucinca2021trust,trattner2026epistemic}. These findings motivate measuring both the magnitude and sign of reviewer-development yield alongside current review outcomes.

\paragraph{Publication infrastructure and scholarly incentives.}
Publication reform addresses the infrastructure and incentives that generate review work. Agentic publication protocols package narratives, code, data, and machine-readable interfaces~\citep{lu2026agentic}. Other proposals decouple dissemination from credentialing, replace one-time gates with attributed commentary, or add refutation tracks~\citep{sankaralingam2025impact,lorig2026publishing,schaeffer2025refutations}. Our model distinguishes three policy channels addressed by these proposals: current human-review load, future reviewer expertise, and submission-demand growth.

\section{A Dynamic Model of Reviewer Capital}
\label{sec:model}

\subsection{Review demand and reviewer-capital dynamics}

Consider review cycle $t$ under policy $\pi$. Demand $D_t>0$ is measured in standardized, decision-usable review episodes, and reviewer capital $K_t>0$ in expertise-adjusted reviewer-equivalents. The service rate $g_\pi>0$ is the number of qualifying review episodes completed per reviewer-equivalent per cycle; it incorporates usable time and workflow efficiency. Reviews qualify against a common immediate-quality floor $Q_{\min}$. The load ratio and completed service are
\begin{equation}
    \rho_t\equiv\frac{D_t}{g_\pi K_t},
    \qquad R_t=\min\{D_t,g_\pi K_t\}.
    \label{eq:normalized-load}
\end{equation}
The system is capacity-constrained at $\rho_t\geq1$ and strictly overloaded at $\rho_t>1$. Reviewer capital describes durable capability; temporary time savings enter the service rate.

Demand grows at rate $\gamma\geq0$. Reviewer capital loses a share $\delta\in[0,1)$ to attrition or obsolescence, receives effective entry at rate $j\geq0$, and changes through completed reviews:
\begin{equation}
\begin{aligned}
    D_{t+1}&=(1+\gamma)D_t,\\
    K_{t+1}&=(1-\delta+j)K_t+\alpha\ell_\pi(\rho_t)R_t.
\end{aligned}
\label{eq:capital-stock-flow}
\end{equation}
Here $\ell_\pi(\rho)$ is the signed development yield per completed review: gains or losses in subsequent independent reviewing capability. The factor $\alpha>0$ converts development units to reviewer-equivalents. Negative yield represents losses relative to the entry-and-attrition baseline. Appendix~\ref{app:model-conditions} gives the full notation and the yield bound ensuring positive capital.

We assume that overload reduces development yield through changes in attention, deliberation, and reliance on assistance. In the capacity-constrained regime, completed reviews per reviewer-equivalent are fixed at $g_\pi$, so this assumption concerns the developmental value of those reviews.
\begin{assumption}[Overload-sensitive reviewer development]
\label{ass:overload-learning}
For a fixed policy $\pi$, $\ell_\pi$ is continuous and strictly decreasing on the capacity-constrained domain $[1,\infty)$.
\end{assumption}
This behavioral response is an empirical target for the evaluation in Section~\ref{sec:evaluation}. The baseline holds service rate fixed within each policy; policy comparisons also hold $j,\delta,\alpha,\gamma$ fixed.

In the capacity-constrained regime, the \emph{sustainability margin} measures reviewer-capital growth relative to demand growth:
\begin{equation}
    \Margin_\pi(\rho)=j-\delta+\alpha g_\pi\ell_\pi(\rho)-\gamma.
    \label{eq:sustainability-margin}
\end{equation}
A positive margin means that capacity grows faster than demand and next-cycle load falls; a negative margin means that load rises. This balance separates the effects of recruitment, attrition, workflow design, and submission growth.

\subsection{Sustainability thresholds and throughput--development trade-offs}

Within the capacity-constrained regime, Equation~\ref{eq:capital-stock-flow} gives the one-cycle load map
\begin{equation}
    \rho_{t+1}=F_\pi(\rho_t)
    \equiv\rho_t\frac{1+\gamma}
    {1+j-\delta+\alpha g_\pi\ell_\pi(\rho_t)}.
    \label{eq:load-map}
\end{equation}
Load is unchanged when reviewer-capital growth matches demand growth. The corresponding zero-margin threshold satisfies
\begin{equation}
    \ell_\pi(\rho_\pi^\star)
    =\frac{\gamma+\delta-j}{\alpha g_\pi}.
    \label{eq:threshold-condition}
\end{equation}
Under Assumption~\ref{ass:overload-learning}, if the right-hand side lies in the range of $\ell_\pi$ on $[1,\infty)$, this threshold is unique: load decreases from states below it and increases from states above it within the capacity-constrained domain while the policy remains fixed. Figure~\ref{fig:loadmap}a illustrates this direction of motion; Proposition~\ref{prop:threshold} in Appendix~\ref{app:dynamics} gives the formal result, proof, and boundary cases.

\begin{figure}[H]
    \centering
    \includegraphics[width=\linewidth]{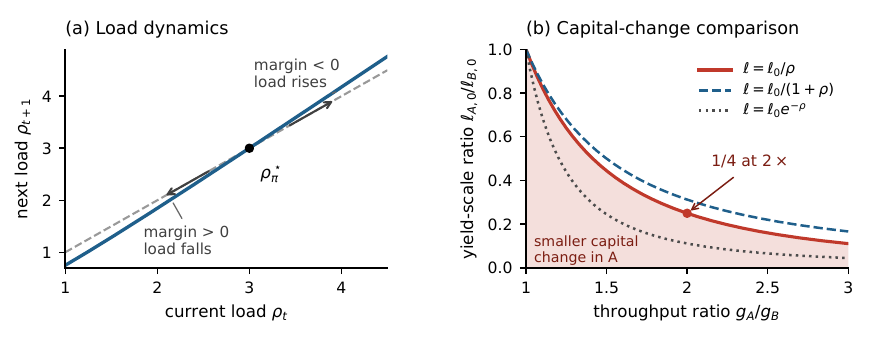}
    \caption{Two implications of the reviewer-capital model, using illustrative, uncalibrated parameters. (a) Under a fixed policy, load decreases from states below the zero-margin threshold and increases from states above it; the dashed line marks unchanged load. (b) At matched initial demand and capital, each curve bounds the region in which a faster workflow produces a smaller review-induced capital change for the indicated yield family. Shading marks this region for $\ell=\ell_0/\rho$; the marked point shows its $1/4$ yield-scale boundary at twice the throughput. Comparisons in (b) use $D/K=3$, $g_B=1$, and $1<g_A/g_B\leq3$, so both policies are capacity-constrained. Appendices~\ref{app:dynamics} and~\ref{app:paradox-region} give parameters and derivations.}
    \label{fig:loadmap}
\end{figure}

Higher throughput acts through two channels: it completes more reviews and, at the same initial demand and reviewer capital, lowers normalized load. Under Assumption~\ref{ass:overload-learning}, lower load also improves development yield. If the yield function is unchanged and nonnegative, both effects increase reviewer-capital replenishment. A workflow that displaces judgment-bearing practice can instead lower the yield function enough to offset these benefits.

To compare workflows, start assisted policy $A$ and baseline $B$ from the same demand $D$ and capital $K$, with both policies capacity-constrained. Write $d=D/K$, so their loads are $\rho_\pi=d/g_\pi$. The signed review-induced capital-change rate per unit of existing capital is $\Phi_\pi(d)=\alpha g_\pi\ell_\pi(d/g_\pi)$, which includes both channels. An assisted workflow completes more reviews but produces a smaller review-induced capital change when
\begin{equation}
    g_A>g_B,\qquad
    g_A\ell_A(\rho_A)<g_B\ell_B(\rho_B).
    \label{eq:capacity-paradox-condition}
\end{equation}
We call this relative, one-cycle trade-off the \emph{reviewer-capital paradox}. Both workflows can still produce positive capital growth; keeping pace with demand additionally depends on the margin in Equation~\ref{eq:sustainability-margin}.

For example, let $\ell_\pi(\rho)=\ell_{\pi,0}/\rho$ with positive yield scales. If $g_A=2g_B$ and $d\geq2g_B$, the assisted workflow produces a smaller review-induced capital change precisely when
\begin{equation}
    \frac{\ell_{A,0}}{\ell_{B,0}}<\frac14.
    \label{eq:inverse-yield-example}
\end{equation}
Thus, in this family, doubling throughput requires a reduction of more than 75\% in the yield scale to outweigh the combined benefits of more completed reviews and lower load. Figure~\ref{fig:loadmap}b shows this boundary alongside two other yield families. Appendix~\ref{app:paradox-region} gives the derivations and the qualifications for signed yields. Workflow evaluation should measure how these effects change current review quality, human time, and later independent performance.

\section{A Three-Layer Architecture}
\label{sec:architecture}

The model connects three targets for intervention: current human-review demand, reviewer development, and submission-demand growth. We organize them into automated admissibility checks, human--AI deliberation, and scholarly-credit reform (Table~\ref{tab:layers}). Each layer addresses a different part of the capacity balance. Appendix~\ref{app:composed-margin} combines their effects algebraically.

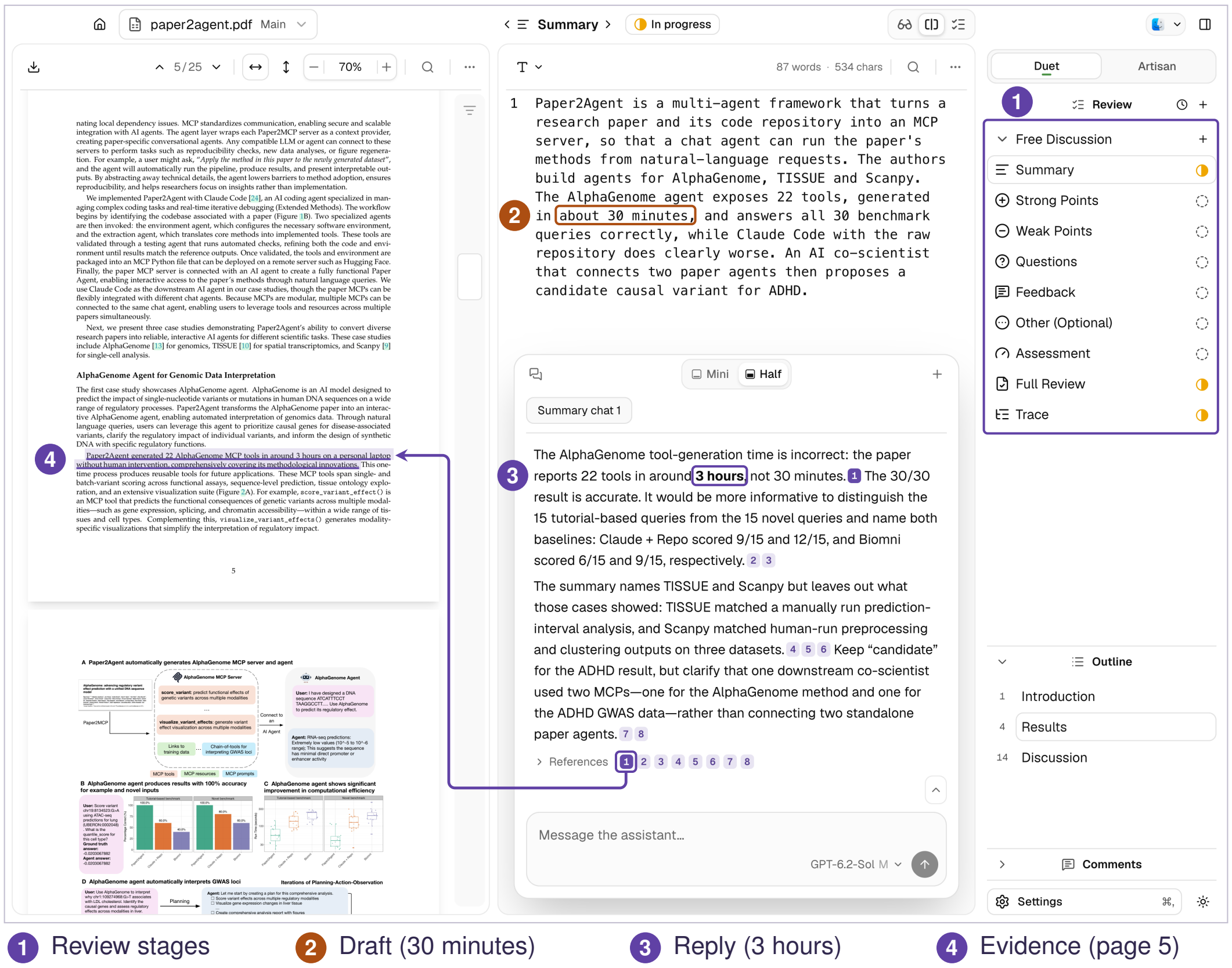
\begin{figure}[htbp]
    \centering
    \input{figures/catalex/evidence}
    \caption{Checking a summary of Paper2Agent~\citep{miao2025paper2agentreimaginingresearchpapers} in Catalex's Reviewer mode. We deliberately wrote ``30 minutes'' in the draft. The assistant flagged the error. The arrow connects its first citation to the underlined passage on page~5, which reports around three hours to generate 22 AlphaGenome tools.}
    \label{fig:had-example}
\end{figure}

\begingroup
\setlength{\parskip}{3pt}
\setlength{\intextsep}{4pt}
\begin{table}[H]
\centering\small\setlength{\tabcolsep}{4pt}
\caption{Interventions, their primary model channels, and the outcomes needed to evaluate them.}
\label{tab:layers}
\begin{tabularx}{\linewidth}{@{}>{\raggedright\arraybackslash}p{0.8cm}>{\raggedright\arraybackslash}p{2.65cm}>{\raggedright\arraybackslash}p{3cm}>{\raggedright\arraybackslash}X@{}}
\toprule
Layer & Intervention & Model channel & Evaluation \\
\midrule
1 & Automated admissibility checks & Human-facing demand and current load & Effective demand removed, false findings, appeal costs, and human time saved \\
\addlinespace[3pt]
2 & Human--AI deliberation & Throughput $g_\pi$ and development $\ell_\pi$ & Current review quality, human time, and delayed unaided transfer \\
\addlinespace[3pt]
3 & Scholarly-credit reform & Demand growth $\gamma$ & Submission choices across venues and cycles, credit distribution, and gaming \\
\bottomrule
\end{tabularx}
\end{table}

An allocation principle follows: automate clerical work and preserve opportunities to exercise scientific judgment. Reference resolution, artifact presence, declared execution, and format compliance have comparatively crisp machine-checkable outputs. Reconstructing a contribution, assessing evidence, weighing novelty, and calibrating uncertainty require interpretation and may develop reviewer capability. For tasks that combine verification and interpretation, agents can return inspectable findings for reviewers to assess.

\subsection{Layer 1: Agent-verifiable admissibility}
\label{sec:layer1}

Layer~1 moves machine-checkable work before human review. We propose a Research Interface Contract (RIC) through which a submission specifies its artifacts, permitted execution, and claim--output links. Checks cover reference resolution, artifact presence, declared execution, provenance declarations, and candidate near duplicates. Their output is an auditable admissibility ledger. Reviewers assess the scientific significance of those findings, including whether an executed artifact supports a claim or a retrieved similarity warrants further investigation.

\paragraph{Admissibility checks and adjudication.}
Manuscripts are author-controlled inputs. Hidden instructions embedded in PDFs can redirect LLM-generated reviews~\citep{collu2026misleading,keuper2025prompt}; rhetorical rewrites that preserve reported scientific content can also change AI review scores~\citep{li2026rhetoric}. The proposed workflow assigns verification findings to agents and scientific judgments and appeals to human reviewers. Security evaluation must cover the complete path from manuscript to finding to human decision, including indirect influence through misleading findings.

Filtering reduces current human-facing load. With a fixed filtering share, the remaining demand grows at the same rate as raw submissions. Under Assumption~\ref{ass:overload-learning}, correct filtering also improves the current margin by reducing pressure on reviewer development, provided both the original and filtered states remain capacity-constrained and other terms are held fixed. Appendices~\ref{app:filtering} and~\ref{app:composed-margin} derive these effects and the filtering share needed to cross below a threshold.

ICLR 2026 desk-rejected 779 of 19,525 valid submissions, or approximately 4\%~\citep{iclr2026retrospective}. Confirmed hallucinated references were among the grounds for desk rejection and overlap directly with the proposed reference-resolution checks. The broader value of automated checks may lie in displacing clerical reviewer work. Evaluation against a no-filter baseline should measure correctly removed demand and human time saved, together with false findings, audits, appeals, and escalations. Time savings that increase qualified service enter $g_\pi$; their effects on development require measurement. Appendix~\ref{app:layer-details} specifies the contract and threat model.

\subsection{Layer 2: Human--AI deliberation and reviewer development}
\label{sec:layer2}

Layer~2 concerns the practice retained within an assisted review. Delegation-oriented systems may increase service rate by drafting review content, whereas deliberative systems ask reviewers to reconstruct arguments, evaluate evidence, and resolve disagreements. Their developmental effect can be assessed through \emph{delayed unaided transfer}: performance on a new manuscript after a retention interval, with the tool removed.

\begin{samepage}
In Catalex's Reviewer mode, reviewers write a section before selecting \emph{Check my draft}. A citation in the assistant's reply opens the relevant passage in the paper (Figure~\ref{fig:had-example}). Reviewers decide what to revise and assign the scores themselves. We have not yet evaluated this workflow empirically. Appendix~\ref{app:had} describes the protocol.

\end{samepage}
\endgroup

\begin{samepage}
HAD is designed to keep reviewers engaged in reconstructing and defending scientific judgments. That engagement may support learning but increase review time. Section \ref{sec:evaluation} proposes a comparison against unaided reviewing and AI drafting followed by editing, using measures that can also evaluate other assisted workflows.

\end{samepage}

\subsection{Layer 3: Open scholarly curation and credit reform}
\label{sec:layer3}

Layer~3 addresses the submission externality. A conference acceptance bundles dissemination, scarce synchronous attention, career credit, and a noisy estimate of long-run scientific value. Open deposition, attributed commentary, replication and correction lineages, and refutation tracks can separate these functions. Conference acceptance can then allocate scarce synchronous attention while community curation updates assessments of scientific value over time.

A concrete intervention would recognize documented replications, corrections, reusable artifacts, or substantive curation in promotion and funding assessments. The proposed behavioral mechanism is substitution: durable credit for these activities could reduce authors' dependence on repeated acceptance-seeking submissions. In the model, a realized reduction in demand growth increases the sustainability margin and, where an internal threshold with negative yield slope exists, moves that threshold to a higher load. Appendix~\ref{app:demand-growth} gives the comparative statics.

To test whether credit reform reduces system-wide submission growth rather than shifting submissions between venues, phased or randomized rollouts should track author behavior across venues and cycles. The same evaluation should examine credit concentration and manipulation through model-generated commentary or coordinated amplification.

\subsection{Coordinating the layers}

The three layers are intended to operate as a coordinated workflow rather than as independent interventions. Layer~1 changes what reaches human review. Where appropriate, submissions can expose machine-verifiable interfaces so agents can check whether declared research products exist and behave as reported. Examples include structured references, executable artifacts, reproducible repositories, APIs, provenance records, and explicit claim--output links. These checks do not determine scientific merit. Instead, these checks operate through two distinct channels. Removing eligible review episodes before human assignment reduces effective human-review demand to $\widetilde D_t=(1-q_t)D_t$, where $q_t\in[0,1)$ is the share correctly and effectively removed. Automating clerical checks within assigned reviews may increase $g_\pi$ or change $\ell_\pi$. A constant filtering share reduces the level of human-facing demand without changing its growth rate $\gamma$.

Layer~3 targets the incentives that generate future demand. Research need not obtain all of its visibility and scholarly credit through conference acceptance. Authors can disseminate work through attributed blog posts, interactive demonstrations, open repositories, and public scholarly platforms such as alphaXiv, where claims, artifacts, replications, corrections, and subsequent commentary remain visible over time. Such visibility may increase reputational accountability for low-quality or poorly supported work while allowing useful contributions to accumulate recognition outside a binary acceptance decision. Under this arrangement, peer review for a conference can play a narrower role: allocating scarce conference attention and determining eligibility for a particular venue, rather than serving as the primary currency of a researcher's scientific value. If alternative forms of durable scholarly credit reduce repeated acceptance-seeking submissions, their realized effect in the model is a lower demand-growth rate $\gamma$.

Layers~1 and~3 can therefore create room for Layer~2. When mechanically checkable work is removed before review and acceptance-seeking demand grows more slowly, human reviewers can spend a larger share of their limited attention on submissions that warrant substantive scientific judgment. That attention need not be converted entirely into higher throughput $g_\pi$. Some of it can instead be invested in reconstructing claims, examining evidence, calibrating uncertainty, and resolving disagreements. In Catalex, reviewers can check the assistant's objections against the manuscript and decide which changes to make. A separate trace records consultations and the wording retained from accepted suggestions. The goal is to increase $g_\pi$ while preserving or potentially improving the developmental yield $\ell_\pi$ that contributes to future reviewer capital $K_t$.

The architecture should therefore be evaluated as a whole: its effects on current human-review load, qualified throughput, submission-demand growth, and reviewers’ subsequent independent performance.

\section{Evaluation and Limitations}
\label{sec:evaluation}

\subsection{Evaluating subsequent independent reviewing performance}

The evaluation asks whether reviewing improves later independent performance and how AI assistance changes that development. A study should collect repeated unaided baselines and randomize participants within expertise strata to a control condition, unaided review, AI drafting followed by editing, or deliberation. A waitlist control estimates common change over time; matched reading without review additionally tests the developmental contribution of reviewing beyond paper exposure.

After a retention interval, participants review a new manuscript without AI assistance. Manuscripts should be matched and counterbalanced, with prior familiarity recorded. Senior adjudicators blind to condition should assess issue coverage, unsupported criticism, specificity, and calibration, including valid issues outside their initial reference set. A secondary manipulation can vary time per review at fixed assignment count to examine deadline pressure. Because this can also change throughput, it probes the proposed pressure mechanism without separately identifying the structural response to venue-wide load.

Report current quality, reviews meeting the common quality floor per unit of human time, and control-adjusted delayed transfer per unit of human time. Repeated baselines and the control account for common pre--post change. These are workflow-level outcomes; mapping them to latent reviewer capital and development yield requires further measurement. To assess how reviewers use feedback, examine both manual revisions and accepted rewrites (Figure~\ref{fig:had-trace}). Appendix~\ref{app:evaluation} specifies the protocol, estimands, and identification argument.

\subsection{Model scope and evidence}

The model is aggregate and uncalibrated. Its overload-sensitive development assumption requires direct evidence from scientific peer review, and reviewer capital combines entry of capable reviewers with improvement among existing reviewers. Alternative entry, attrition, or demand dynamics can change threshold existence and stability; Appendix~\ref{app:demand-entry} gives an entry mechanism that can make a threshold attracting. The baseline tracks human reviewer capital and AI-assisted service; independent autonomous AI-review capacity is outside its scope.

The RIC is a proposed specification, and the effect of scholarly-credit reform on submission behavior remains untested. For HAD, the next step is the controlled evaluation described above. Longer follow-up is needed to connect delayed performance in a study to reviewer capacity across conference cycles. We invite contributions to Catalex's Reviewer mode and partnerships with venues and reviewer cohorts for large-scale experiments and longitudinal field deployments.

\subsection{Deployment safeguards}

Venue deployment requires reviewer notice, confidentiality protection, minimized trace retention, appeal routes, and preregistered stopping rules for harmful challenges, excessive time, or quality-floor violations. Adversarial tests should cover instruction injection and rhetorical manipulation throughout the assisted workflow. Trace-based credit can encourage gaming and discourage minority judgments, while new credit systems may concentrate benefits by institution or career stage. Appendix~\ref{app:layer-details} details these risks and the safeguards needed to use Catalex at a venue.

\section{Conclusion}
\label{sec:conclusion}

Review workflows shape both the service a community supplies today and the expertise available in future cycles. Our model identifies a conditional threshold between decreasing and increasing review load and shows when lower development yield can outweigh an assisted workflow's throughput gains. The three-layer architecture connects this capacity balance to automated checks, deliberative review, and scholarly-credit reform. Delayed unaided performance provides a way to test whether the resulting workflows develop independent scientific judgment alongside immediate workload relief.

\bibliographystyle{plainnat}
\bibliography{references}

\clearpage
\appendix

\section{Derivation and Scope of the Reviewer-Capital Dynamics}
\label{app:dynamics}

\subsection{Notation and model conditions}
\label{app:model-conditions}

Table~\ref{tab:notation} collects the model notation. Additional intervention and evaluation quantities are defined in Appendices~\ref{app:paradox-region} and~\ref{app:evaluation}.

\begin{table}[htbp]
\centering\small
\caption{Core notation and auxiliary quantities used in the derivations.}
\label{tab:notation}
\begin{tabularx}{\linewidth}{@{}l>{\raggedright\arraybackslash}X@{}}
\toprule
Symbol & Meaning \\
\midrule
$D_t$, $R_t$ & Demand and completed service, in standardized review episodes \\
$K_t$ & Effective reviewer capital, in expertise-adjusted reviewer-equivalents \\
$g_\pi$ & Qualified review episodes per reviewer-equivalent per cycle \\
$Q_{\min}$ & Common immediate-quality floor for counted service \\
$\ell_\pi(\rho)$ & Signed development yield per completed review at load $\rho$ \\
$\alpha$ & Conversion from development units to reviewer-equivalents \\
$\gamma$, $\delta$, $j$ & Demand growth, capital attrition, and effective entry rates \\
$J_t$ & Effective capital entering the reviewer pool in cycle $t$ \\
$\rho_t$ & Demand-to-capacity ratio, $D_t/(g_\pi K_t)$ \\
$r_\pi$, $\Margin_\pi$ & Capital growth rate and its margin over demand growth \\
$F_\pi$ & One-cycle load map under a fixed policy \\
$\rho_\pi^\star$, $\ell_{\mathrm{crit},\pi}$ & Zero-margin load and corresponding development yield \\
$d$, $\Phi_\pi(d)$ & Common demand per unit capital and review-induced capital-change rate \\
$\eta$ & Additional effective entry per unit demand in the entry extension \\
\bottomrule
\end{tabularx}
\end{table}

Let $D_0,K_0,g_\pi,\alpha>0$, $\gamma,j\geq0$, and $\delta\in[0,1)$. The yield function $\ell_\pi:(0,\infty)\to\mathbb R$ satisfies Assumption~\ref{ass:overload-learning} on $[1,\infty)$. We also impose
\begin{equation}
\ell_\pi(\rho)>-\frac{1-\delta+j}{\alpha g_\pi}
\qquad\text{for all }\rho>0.
\label{eq:positive-capital}
\end{equation}
Since $R_t/K_t\leq g_\pi$, this bound keeps $K_{t+1}$ positive even for negative development yield. Positive yield adds capability through review; negative yield reduces capital relative to the baseline $(1-\delta+j)K_t$. Entry is already effective capital, so the benchmark $J_t=jK_t$ abstracts from the time needed to train new reviewers.

For general entry, the stock-flow equation is
\begin{equation}
K_{t+1}=(1-\delta)K_t+J_t+\alpha\ell_\pi(\rho_t)R_t.
\label{eq:general-capital-flow}
\end{equation}
Substituting $J_t=jK_t$ gives Equation~\ref{eq:capital-stock-flow}. Workflow comparisons hold $j,\delta,\alpha,\gamma$ fixed and apply the same $Q_{\min}$. They start from common $(D_t,K_t)$, which generally gives different normalized loads across policies.

\subsection{Reduction to a one-dimensional load map}

On the capacity-constrained branch, define
\begin{equation}
    r_\pi(\rho)\equiv j-\delta+\alpha g_\pi\ell_\pi(\rho).
\label{eq:capital-growth}
\end{equation}
Here $R_t=g_\pi K_t$, $J_t=jK_t$, and $D_{t+1}=(1+\gamma)D_t$. Equation~\ref{eq:capital-stock-flow} becomes
\begin{align}
K_{t+1}
&=(1-\delta)K_t+jK_t+\alpha\ell_\pi(\rho_t)g_\pi K_t\\
&=\left[1-\delta+j+\alpha g_\pi\ell_\pi(\rho_t)\right]K_t\\
&=[1+r_\pi(\rho_t)]K_t.
\end{align}
Because $g_\pi$ is fixed within a policy,
\begin{align}
\rho_{t+1}
&=\frac{D_{t+1}}{g_\pi K_{t+1}}\\
&=\frac{(1+\gamma)D_t}{g_\pi[1+r_\pi(\rho_t)]K_t}\\
&=\rho_t\frac{1+\gamma}{1+r_\pi(\rho_t)},
\end{align}
Substituting the definition of $r_\pi$ gives the explicit load map in Equation~\ref{eq:load-map}.

Figure~\ref{fig:loadmap}a uses $\ell_\pi(\rho)=0.6/\rho$, $g_\pi=1$, $\gamma=0.2$, $j=\delta=0.05$, and $\alpha=1$, giving $\rho_\pi^\star=3$. These illustrative parameters specify the plotted load map.

\subsection{The margin determines the direction of motion}

Since $\Margin_\pi(\rho)=r_\pi(\rho)-\gamma$,
\begin{align}
F_\pi(\rho)-\rho
&=\rho\left[\frac{1+\gamma}{1+r_\pi(\rho)}-1\right]\\
&=-\frac{\rho\,\Margin_\pi(\rho)}{1+r_\pi(\rho)}.
\label{eq:exact-load-change}
\end{align}
For $\rho>0$ and $1+r_\pi(\rho)>0$, load moves opposite the sign of the margin. A positive fixed point satisfies
\begin{equation}
\Margin_\pi(\rho^\star)=0
\Longleftrightarrow
r_\pi(\rho^\star)=\gamma
\Longleftrightarrow
\ell_\pi(\rho^\star)=\frac{\gamma+\delta-j}{\alpha g_\pi}.
\end{equation}

\subsection{Existence, uniqueness, and local instability}

\begin{proposition}[Repelling sustainability threshold]
\label{prop:threshold}
Under the conditions in Appendix~\ref{app:model-conditions}, suppose the zero-margin yield
$\ell_{\mathrm{crit},\pi}\equiv(\gamma+\delta-j)/(\alpha g_\pi)$ lies in the range of $\ell_\pi$ on $[1,\infty)$. Then there is a unique $\rho_\pi^\star\geq1$ such that $\ell_\pi(\rho_\pi^\star)=\ell_{\mathrm{crit},\pi}$, and
\[
\rho<\rho_\pi^\star\Longrightarrow F_\pi(\rho)<\rho,
\qquad
\rho>\rho_\pi^\star\Longrightarrow F_\pi(\rho)>\rho
\]
within the capacity-constrained domain and while the policy remains fixed. If $\ell_\pi$ is differentiable at the threshold with $\ell_\pi'(\rho_\pi^\star)<0$, then $F_\pi'(\rho_\pi^\star)>1$.
\end{proposition}

\begin{proof}
Let $\mathcal I=[1,\infty)$. Under Assumption~\ref{ass:overload-learning}, if $\ell_{\mathrm{crit},\pi}\in\ell_\pi(\mathcal I)$, continuity gives existence and strict monotonicity gives uniqueness of $\rho_\pi^\star$. For $\rho<\rho_\pi^\star$, $\ell_\pi(\rho)>\ell_\pi(\rho_\pi^\star)$, so $\Margin_\pi(\rho)>0$ and $F_\pi(\rho)<\rho$. The inequalities reverse above the threshold.

Differentiating Equation~\ref{eq:load-map} gives
\begin{equation}
F_\pi'(\rho)
=\frac{1+\gamma}{1+r_\pi(\rho)}
-\frac{\rho(1+\gamma)r_\pi'(\rho)}{[1+r_\pi(\rho)]^2}.
\end{equation}
At a fixed point where $\ell_\pi$ is differentiable and $\ell_\pi'(\rho_\pi^\star)<0$, we have $r_\pi(\rho_\pi^\star)=\gamma$, hence
\begin{equation}
F_\pi'(\rho_\pi^\star)
=1-\frac{\rho_\pi^\star\alpha g_\pi
\ell_\pi'(\rho_\pi^\star)}{1+\gamma}>1.
\end{equation}

\end{proof}

\subsection{Boundary cases and comparative statics}

An internal threshold need not exist. If $j\geq\gamma+\delta$, then $\ell_{\mathrm{crit},\pi}\leq0$; with nonnegative development yield, entry alone prevents reviewer capital from falling behind demand, while sufficiently negative yield can still make the margin negative. If $\ell_{\mathrm{crit},\pi}$ exceeds the supremum of the yield on the capacity-constrained domain, the margin is negative throughout that domain. If it lies at or below the infimum, load falls throughout the domain.

The zero-margin-yield comparative statics are
\begin{equation}
\frac{\partial\ell_{\mathrm{crit}}}{\partial\gamma}
=\frac{\partial\ell_{\mathrm{crit}}}{\partial\delta}
=\frac{1}{\alpha g_\pi}>0,
\qquad
\frac{\partial\ell_{\mathrm{crit}}}{\partial j}
=-\frac{1}{\alpha g_\pi}<0.
\end{equation}
When $\gamma+\delta-j>0$, increasing $g_\pi$ lowers the per-review yield required for sustainability if the yield function itself is held fixed. Cross-policy substitution can reverse the total change by shifting $\ell_\pi$ downward.

\subsection{Demand-proportional effective entry}
\label{app:demand-entry}

Let immediately usable entry rise with demand:
\begin{equation}
J_t=jK_t+\eta D_t,
\qquad \eta\geq0.
\end{equation}
Since $D_t=\rho_tg_\pi K_t$ on the capacity-constrained branch,
\begin{equation}
r_{\pi,\eta}(\rho)
=j-\delta+\alpha g_\pi\ell_\pi(\rho)+\eta g_\pi\rho.
\end{equation}
At any fixed point,
\begin{equation}
F_{\pi,\eta}'(\rho_{\pi,\eta}^\star)
=1-\frac{\rho_{\pi,\eta}^\star g_\pi
[\alpha\ell_\pi'(\rho_{\pi,\eta}^\star)+\eta]}
{1+\gamma}.
\end{equation}
The fixed point remains monotonically repelling when
$-\alpha\ell_\pi'(\rho_{\pi,\eta}^\star)>\eta$.
If instead
\[
0<\frac{\rho_{\pi,\eta}^\star g_\pi
[\alpha\ell_\pi'(\rho_{\pi,\eta}^\star)+\eta]}
{1+\gamma}<2,
\]
it is locally attracting. Demand-proportional entry can therefore be locally stabilizing under this condition and can invalidate Proposition~\ref{prop:threshold}'s qualitative conclusion.

\subsection{Scope outside the capacity-constrained branch}

Proposition~\ref{prop:threshold} describes the direction of load change within the capacity-constrained branch. Below $\rho_\pi^\star$, load may leave this branch, where service becomes $R_t=D_t$. Above the threshold, load rises while the assumptions and policy remain unchanged. A global analysis would also specify behavior after leaving the branch and institutional responses through assignment rules, deadlines, entry, incentives, or AI policy.

\section{Policy Comparisons and Layer Algebra}
\label{app:paradox-region}

\subsection{Review-induced capital change at matched demand}

Write $d=D_t/K_t$. The signed review-induced capital-change rate per unit of existing capital is
\begin{equation}
    \Phi_\pi(d)\equiv\alpha g_\pi\ell_\pi(d/g_\pi)
    \label{eq:capital-change}
\end{equation}
when $d\geq g_\pi$. With common entry and attrition, the next-cycle capital difference between two policies is $K_t[\Phi_A(d)-\Phi_B(d)]$. Equation~\ref{eq:capacity-paradox-condition} is therefore equivalent to
\begin{equation}
    \Phi_A(d)<\Phi_B(d),\qquad
    g_A>g_B,\qquad d\geq g_A.
    \label{eq:capital-paradox-expanded}
\end{equation}
This compares the signed changes under two policies within one cycle. Absolute decline in $K_t$ requires $j-\delta+\Phi_\pi(d)<0$, whereas rising load requires $\Margin_\pi(d/g_\pi)<0$.

\subsection{Throughput with a fixed yield function}

At common $d$, let $\Phi(g;d)=\alpha g\ell(d/g)$ and $\rho=d/g$, with a common differentiable yield function and $g\leq d$. Then
\begin{equation}
    \frac{\partial\Phi}{\partial g}
    =\alpha[\ell(\rho)-\rho\ell'(\rho)].
    \label{eq:throughput-benefit}
\end{equation}
For a nonnegative yield function satisfying Assumption~\ref{ass:overload-learning}, this derivative is positive: strict decrease and nonnegativity on $[1,\infty)$ imply positive yield at every finite load, while $\ell'\leq0$. Higher throughput increases completed reviews and lowers normalized load. A cross-policy reversal in this case requires a downward change in the yield function. For signed yields, the derivative's sign depends on the balance of $\ell$ and $-\rho\ell'$; Equation~\ref{eq:capital-paradox-expanded} remains the comparison criterion.

\subsection{Comparison regions for three yield families}

Write $x=g_A/g_B$ and $y=\ell_{A,0}/\ell_{B,0}$, with positive yield scales $\ell_{A,0},\ell_{B,0}>0$. With $g_B=1$, the capacity-constrained comparison requires $1<x\leq d$; $x=1$ is the equal-throughput boundary. Equation~\ref{eq:capital-paradox-expanded} gives
\begin{align}
y&<1/x^2,
&&\ell_\pi(\rho)=\ell_{\pi,0}/\rho,\\
y&<(x+d)/[x^2(1+d)],
&&\ell_\pi(\rho)=\ell_{\pi,0}/(1+\rho),\\
y&<e^{-d(1-1/x)}/x,
&&\ell_\pi(\rho)=\ell_{\pi,0}e^{-\rho}.
\end{align}
Figure~\ref{fig:loadmap}b plots the boundaries at $d=3$. At $x=2$, the assisted yield scale must fall below approximately $0.25$, $0.31$, and $0.11$ of baseline, respectively. For $x>d$, policy $A$ clears all demand and the comparison requires the yield function in the under-capacity regime.

\subsection{Filtering and growth}
\label{app:filtering}

Let $q_t\in[0,1)$ be the share of raw human-review demand correctly and effectively removed before review, with $\widetilde D_t=(1-q_t)D_t$. At fixed service rate and capital,
\begin{equation}
    \widetilde\rho_t=(1-q_t)\rho_t,
    \qquad
    1+\widetilde\gamma_t
    =(1+\gamma)\frac{1-q_{t+1}}{1-q_t}.
    \label{eq:filter-growth}
\end{equation}
The second identity follows from
\begin{align}
\frac{\widetilde D_{t+1}}{\widetilde D_t}
&=\frac{(1-q_{t+1})(1+\gamma)D_t}{(1-q_t)D_t}\\
&=(1+\gamma)\frac{1-q_{t+1}}{1-q_t}.
\end{align}
If $q_t=q$, remaining human-facing demand grows at rate $\gamma$. If $q_{t+1}>q_t$, effective demand grows more slowly for that transition. Permanently cancelling positive raw growth requires $(1-q_{t+1})/(1-q_t)\leq1/(1+\gamma)$ eventually, so $1-q_t$ shrinks at least geometrically and $q_t\to1$. A filter bounded away from one cannot eliminate positive exponential growth asymptotically.

For an initial load $\rho^0>\rho^\star$, moving the filtered load below the threshold requires
\begin{equation}
    (1-q)\rho^0<\rho^\star
    \quad\Longleftrightarrow\quad
    q>1-\rho^\star/\rho^0.
\end{equation}
This condition can be compared with observed effective routing rates. False findings, appeal costs, and strategic adaptation require separate accounting: gross flag rates do not identify $q$. Time spent on audits and escalations should be reported alongside clerical time displaced.

\subsection{A composed sustainability margin}
\label{app:composed-margin}

Start from raw demand per unit capital $d=D_t/K_t$. Let Layer~1 remove a share $q$, let $\pi$ denote the Layer~2 workflow, and let a Layer~3 intervention reduce raw demand growth by a realized $\varepsilon\in[0,\gamma]$. Hold $q$ fixed over the transition so that filtering leaves the demand growth rate unchanged. While the filtered state remains capacity-constrained and cross-layer side effects are held fixed,
\begin{equation}
\begin{aligned}
\rho^{(q,\pi)}&=\frac{(1-q)d}{g_\pi},\\
\Margin^{(q,\pi,\varepsilon)}
&=j-\delta+\alpha g_\pi\ell_\pi\!\left(\frac{(1-q)d}{g_\pi}\right)-\gamma+\varepsilon.
\end{aligned}
\label{eq:composed-margin}
\end{equation}
Here $q$ records effective demand removed, $\pi$ determines throughput and development yield, and $\varepsilon$ records the realized author response. Under Assumption~\ref{ass:overload-learning}, increasing $q$ strictly increases this margin while both states remain capacity-constrained. Where $\ell_\pi'(\rho)<0$,
\begin{equation}
    \frac{\partial\Margin}{\partial q}=-\alpha d\ell_\pi'(\rho)>0.
\end{equation}
Filtering moves the system to a load at which development is less impaired. If $q$ varies across cycles, Equation~\ref{eq:filter-growth} supplies the effective demand growth rate that must replace the constant-filter rate in the margin.

\subsection{Demand growth and threshold location}
\label{app:demand-growth}

For a realized reduction $0<\varepsilon\leq\gamma$ in demand growth, holding the workflow and all other parameters fixed,
\begin{equation}
\begin{aligned}
\gamma^{\mathrm{new}}&=\gamma-\varepsilon,\\
\Margin_\pi^{\mathrm{new}}(\rho)&=\Margin_\pi(\rho)+\varepsilon,\\
\ell_{\mathrm{crit},\pi}^{\mathrm{new}}
&=\ell_{\mathrm{crit},\pi}-\frac{\varepsilon}{\alpha g_\pi}.
\end{aligned}
\label{eq:gamma-exchange}
\end{equation}
Where an internal threshold exists and $\ell_\pi'(\rho_\pi^\star)<0$, implicit differentiation of its zero-margin condition gives
\begin{equation}
\frac{\mathrm d\rho_\pi^\star}{\mathrm d\gamma}
=\frac{1}{\alpha g_\pi\ell_\pi'(\rho_\pi^\star)}<0.
\end{equation}
Slower demand growth therefore raises the load at which the system enters the load-amplifying regime. Applying this result to a credit reform requires evidence that the reform changes author behavior and reduces system-wide submission growth.

\subsection{A local margin accounting identity}

Holding load and $\alpha$ fixed for a local comparison,
\begin{equation}
\mathrm d\Margin
=\mathrm dj-\mathrm d\delta
+\alpha\ell\,\mathrm dg
+\alpha g\,\mathrm d\ell
-\mathrm d\gamma.
\end{equation}
This identity separates the terms that can change in the capacity balance. Layer~1 also moves the load at which $\ell(\rho)$ is evaluated; Layer~2 can change $g$, $\ell$, $\delta$, or $j$; Layer~3 may change author behavior, reviewer incentives, and entry together. Table~\ref{tab:layers} records the primary channels, while empirical evaluation must account for these interactions.

\section{Layer Specifications and Open Design Questions}
\label{app:layer-details}

\subsection{A minimal Research Interface Contract}

\begin{table}[htbp]
\centering\small
\caption{Illustrative RIC fields, automated findings, and the assessments assigned to reviewers.}
\label{tab:ric}
\begin{tabularx}{\linewidth}{@{}lXX@{}}
\toprule
Field or check & Machine-verifiable finding & Human assessment required \\
\midrule
References & Entry resolves; cited location is retrievable & Whether the source supports the paper's claim \\
Claim--artifact link & A quantitative claim names a producing artifact & Correctness and potential bias of the artifact \\
Execution contract & Declared entry point runs under bounded inputs & Scientific validity and generalization \\
Provenance & Required declarations exist and are internally consistent & Accuracy of the declarations \\
Similarity & A near-duplicate candidate is retrieved & Whether similarity reflects improper reuse \\
\bottomrule
\end{tabularx}
\end{table}

The submitted manuscript, metadata, figures, and code are untrusted input. Execution should use a network-isolated sandbox, read-only mounts where possible, and strict time, memory, and output limits. Prompt and data channels should be separated. A failed or suspicious check creates a finding for human adjudication, with an appeal route for authors.

\subsection{Human--AI deliberation in Catalex's Reviewer mode}
\label{app:had}

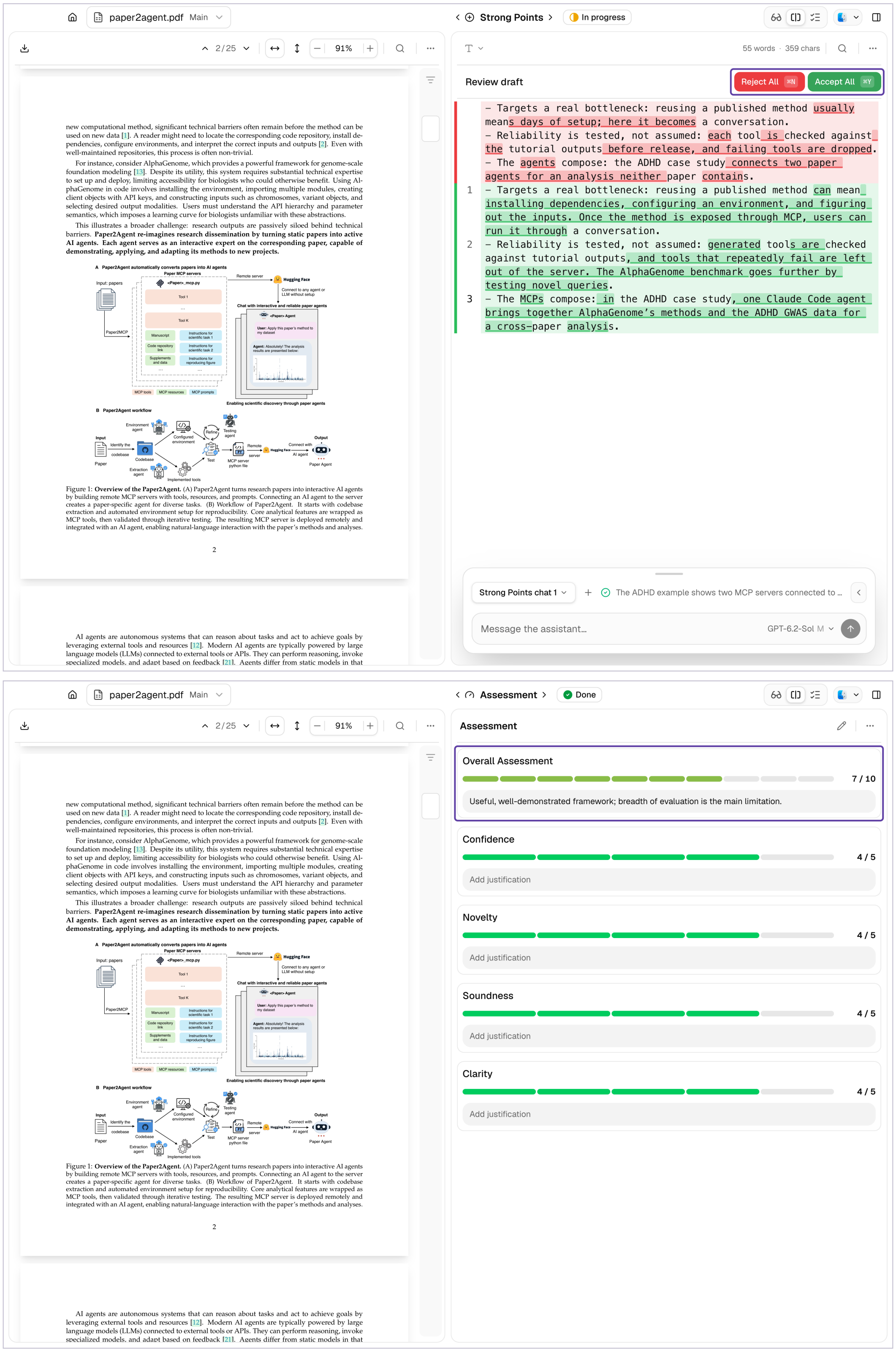
\begin{figure}[p]
    \centering
    \input{figures/catalex/decisions}
    \caption{Editing and scoring in Catalex's Reviewer mode. In \emph{Strong Points} (top), the reviewer accepted the proposed rewrite shown in green below the original draft. In \emph{Assessment} (bottom), the reviewer entered five scores and justified the overall rating of 7/10.}
    \label{fig:had-decisions}
\end{figure}

Reviewers can ask for feedback on a section while the rest of the review is still unwritten. After checking the draft, they can revise it by hand or request a rewrite with \emph{Suggest wording}. Catalex displays the proposed changes for them to accept or reject (Figure~\ref{fig:had-decisions}). A two-pass variant would require a full review and preliminary recommendation before any feedback, at additional human cost.

We used Codex to check the same draft summary of Paper2Agent (arXiv:2509.06917v2) in two sessions. Figure~\ref{fig:had-example} shows the summary check with the sidebar open. In the session documented below, the reviewer drafted all five sections, requested three checks and one rewrite, and entered the scores without assistance (Table~\ref{tab:had-steps}).

\clearpage
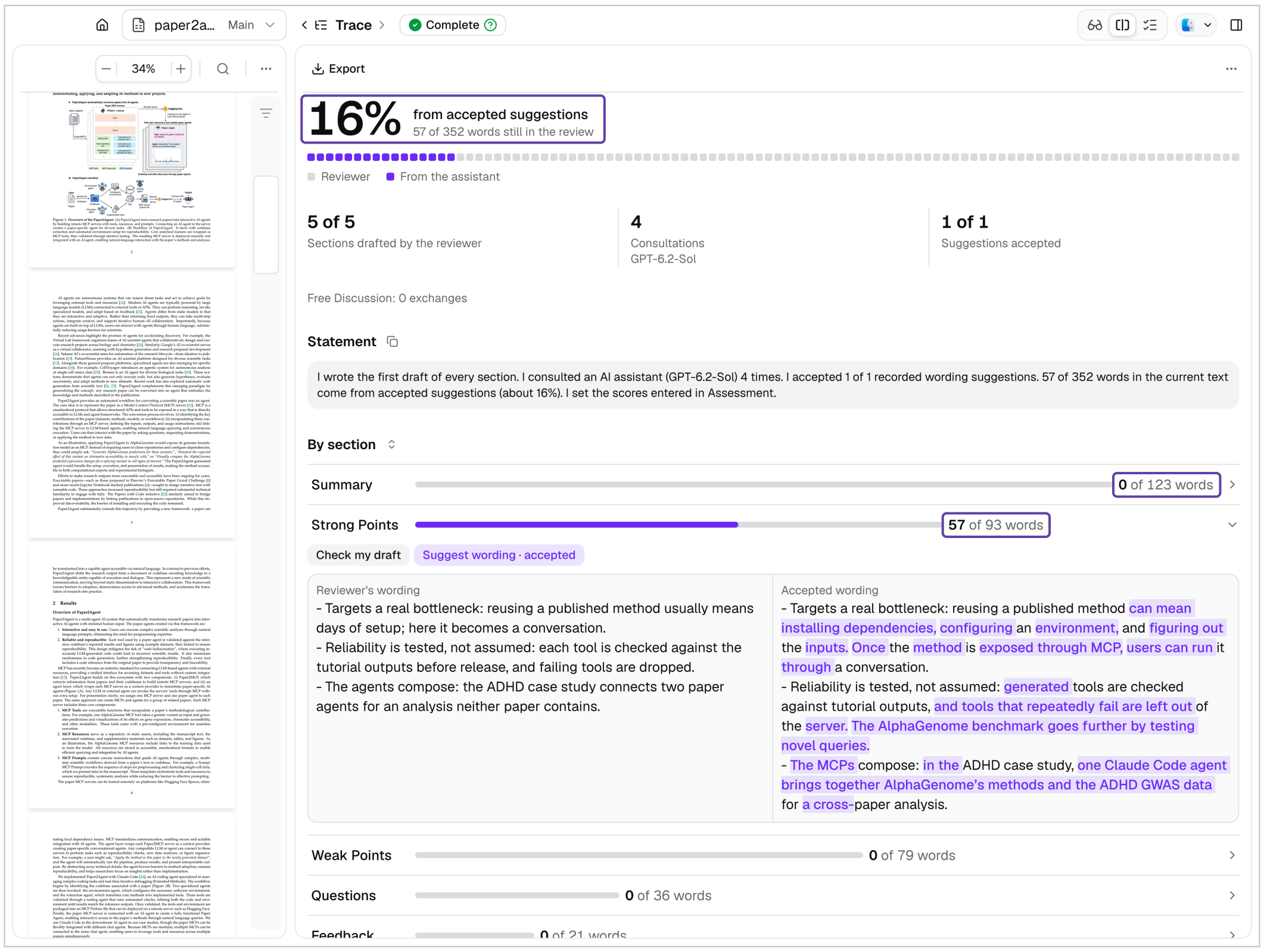
\begin{figure}[H]
    \centering
    \input{figures/catalex/trace}
    \caption{Catalex's \emph{Trace} for the review in Figure~\ref{fig:had-decisions}. Of 352 words in the final review, 57 (16\%) came from the accepted rewrite of \emph{Strong Points}. The assistant also prompted a correction in the summary. Because the reviewer made that edit by hand, the trace attributes none of the summary's 123 words to accepted suggestions.}
    \label{fig:had-trace}
\end{figure}

\begin{table}[H]
\centering\small
\caption{Reviewer decisions and use of Catalex in the Paper2Agent demonstration.}
\label{tab:had-steps}
\begin{tabularx}{\linewidth}{@{}>{\raggedright\arraybackslash}p{2.65cm}>{\raggedright\arraybackslash}X>{\raggedright\arraybackslash}X@{}}
\toprule
Stage & Reviewer action & Assistance or record \\
\midrule
Summary & Corrected the time estimate by hand. & The assistant cited the passage on tool generation. \\
\addlinespace[3pt]
Strong Points & Accepted one proposed rewrite after checking the draft. & The rewrite replaced a claim about days of setup with specific setup tasks. \\
\addlinespace[3pt]
Weak Points & Revised the criticism of the benchmark by hand. & The assistant distinguished the comparative benchmark from other tests. \\
\addlinespace[3pt]
Questions and Feedback & Asked about failed tools and requested a broader evaluation. & The reviewer wrote both sections without consulting the assistant. \\
\addlinespace[3pt]
Assessment & Entered five scores and justified the overall rating. & The justification cites the limited scope of the evaluation. \\
\addlinespace[3pt]
Full Review and Trace & Exported the review and the record of assistance separately. & The trace reports consultations and retained wording by section. \\
\bottomrule
\end{tabularx}
\end{table}

For confidential submissions, a venue would need to approve the model provider and require a no-retention endpoint or self-hosting. It would also need an appeal process and limits on trace retention. We have not evaluated prompt injection, hidden-text handling, latency, or the accuracy of challenges in this workflow. Reviewers can game both consultation counts and the share of suggested wording they retain, so neither should determine reviewer credit. Recording a reviewer's reasoning can also chill minority judgments. A misleading suggestion can influence a score even when only the reviewer enters it. Deployment tests must therefore cover the full path from manuscript to assistant response to reviewer judgment.

\subsection{Open scholarly curation and credit}

A credit mechanism can recognize papers, claims, artifacts, reviews, replications, corrections, and refutations. One candidate identity arrangement combines platform-verified identity, decision-period pseudonymity, and optional delayed signing. These choices require evaluation alongside moderation, appeal, version lineage, discovery, credit aggregation, licensing, and cross-platform identity. Defenses should address model-written commentary, coordinated amplification, citation rings, and reputation transfer. Evaluation should establish whether the credit rule changes submission choices enough to reduce $\gamma$, how credit is distributed, and which new incentives for gaming it creates.

\section{Evaluation Design}
\label{app:evaluation}

\subsection{Questions, arms, and phases}

The full study separates four questions:
\begin{enumerate}
    \item Does authentic reviewing improve later unaided review performance relative to reading-only or waitlist activity?
    \item Does time pressure at constant assignment count reduce that transfer?
    \item Do unaided review, delegation, and deliberation differ in immediate quality, human time, and delayed transfer?
    \item Does an empirical throughput--transfer analogue differ across policies?
\end{enumerate}

Participants are stratified by seniority and expertise match. A baseline phase collects repeated unaided reviews with per-issue confidence. Participants are randomized within expertise strata to a waitlist or reading-only control, unaided review, delegation, or deliberation. Active review arms receive $m$ matched manuscripts; a reading-only control receives matched paper exposure, while a waitlist control receives no intervention reviewing. A retention phase of several weeks is followed by an unaided review of a new manuscript. A real review cycle is often months, so even this interval is a proxy rather than an equivalent longitudinal horizon.

Manuscripts are recent public preprints with identifying cues removed. Prior familiarity is recorded; external search is disallowed during the task; all assisted conditions receive the same underlying model and manuscript access. Matched manuscript sets are counterbalanced across phases, and manuscript is modeled as a random effect. Public manuscripts still create contamination and familiarity risks that de-identification cannot eliminate.

\subsection{Outcomes}

Senior adjudicators blind to arm establish a reference set of substantive issues for each manuscript. Participant issues outside the set are adjudicated as valid, unsupported, or duplicate, avoiding a closed-world assumption. Outcomes include issue coverage, unsupported criticism rate, specificity, review-dimension coverage, and per-issue confidence calibration. Immediate review quality and human time are reported separately. Delayed unaided transfer is the adjusted pre-to-post change on the held-out review. Current assistance gain is the immediate difference between a matched assisted and unaided review; it is distinct from performance after tool removal.

For HAD, we would use Catalex's trace to count consultations and accepted suggestions and estimate the share of suggested wording retained. We would separately record which passages reviewers consult, how they revise their drafts, and how much ownership they report. Measuring shifts from a complete preliminary recommendation would require a two-pass variant that elicits that recommendation before any AI feedback. Acquiescence can be explored with disclosed, deliberately weak challenges, but obvious errors do not represent subtle misleading advice.

\newpage
\subsection{Estimands and identification}

The experiment estimates workflow-level contrasts. To see why the control is necessary, write an observed pre-to-post change as
\begin{equation}
\Delta Q_\pi^{\mathrm{obs}}=b+mc\bar\ell_\pi+e_\pi,
\end{equation}
where $b$ collects common test--retest and natural-change effects, $c$ is an unknown measurement scale, $\bar\ell_\pi$ is average development yield over the intervention reviews, and $e_\pi$ is residual error. Forming the empirical product $(m/T_\pi)(\Delta Q_\pi^{\mathrm{obs}}/m)=\Delta Q_\pi^{\mathrm{obs}}/T_\pi$ leaves nuisance term $b/T_\pi$; when policies take different time, their contrast retains $b(1/T_A-1/T_B)$. Comparing review workflows alone therefore does not identify even an analogue of the paradox product. A waitlist/no-review arm, strengthened by repeated baselines, estimates this common change; a reading-only arm additionally asks whether reviewing adds development beyond exposure to papers.

For an active review policy, define $\widehat{\Delta Q}_\pi=\Delta Q_\pi^{\mathrm{obs}}-\Delta Q_0^{\mathrm{obs}}$, where $0$ denotes the chosen control. Let $m$ be the number of completed intervention reviews, $m_\pi^Q\leq m$ the number meeting $Q_{\min}$, and $T_\pi$ total intervention human time. Report quality-qualified throughput $m_\pi^Q/T_\pi$ and control-adjusted transfer per unit time $\widehat{\Delta Q}_\pi/T_\pi$ separately. When all reviews qualify, $(m/T_\pi)(\widehat{\Delta Q}_\pi/m)=\widehat{\Delta Q}_\pi/T_\pi$ recovers the proposed throughput--transfer analogue. Otherwise, $m/T_\pi$ is raw completion throughput, and learning from reviews below the floor cannot automatically be attributed to counted service. Even when all qualify, these remain empirical analogues: the mapping $c$, reviewer capital, and the scarcity-pressure response are unobserved.

\subsection{Expressing venue priorities}

A venue can report current review quality, delayed unaided performance, and human time separately, or state preferences over their trade-offs. One possible preference representation is
\begin{equation}
    \pi^\star\in\arg\max_\pi
    \left[Q_{\mathrm{now}}(\pi)+\lambda L_{\mathrm{later}}(\pi)
    -\mu T_{\mathrm{human}}(\pi)\right],
    \label{eq:policy-objective}
\end{equation}
where $Q_{\mathrm{now}}$ is current quality, $L_{\mathrm{later}}$ delayed unaided performance, and $T_{\mathrm{human}}$ human time. The weights $\lambda,\mu\geq0$ encode venue priorities and depend on the measurement scales. This expression is an optional decision criterion; the proposed study estimates its constituent outcomes and leaves weight selection to the venue.

\end{document}

%% file: figures/catalex/evidence.tex
\catalexscreen{\includegraphics[width=395bp]{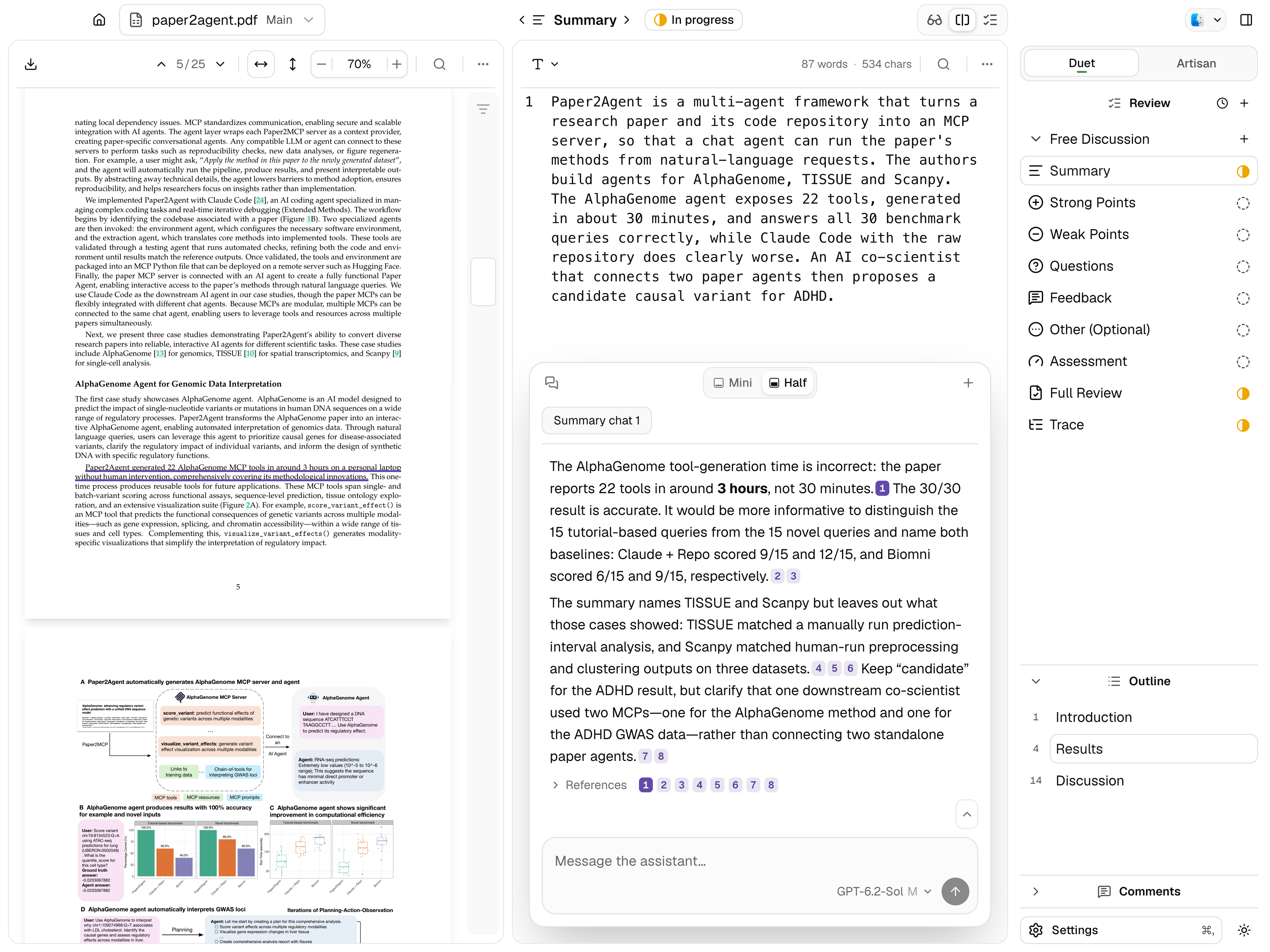}}{
  \draw[focus] (1025,120) rectangle (1270,448);
  \node[marker] at (1060,101) {1};
  \draw[focus,reviewdraft] (577,210) rectangle (723,229);
  \node[marker,fill=reviewdraft] at (534,220) {2};
  \draw[focus] (720,482.5) rectangle (777,502);
  \node[marker] at (532,492) {3};
  \fill[reviewlink,opacity=.14] (84,463.5) rectangle (407,475.5);
  \fill[reviewlink,opacity=.14] (73,475.5) rectangle (373,486);
  \node[marker] at (48,475) {4};
  \draw[focus] (640,781) rectangle (661,802);
  \draw[reviewlink,line width=.9bp,rounded corners=2bp,
        -{Stealth[length=4bp,width=4bp]}]
        (650.5,802) -- (650.5,819) -- (465,819)
        -- (465,471) -- (409,471);
}
\par\vspace{2pt}
\begin{tikzpicture}[x=1bp,y=1bp,inner sep=0pt,outer sep=0pt,
    key/.style={anchor=west,text=reviewink,font=\sffamily\footnotesize},
    num/.style={circle,fill=reviewlink,text=white,font=\sffamily\bfseries\scriptsize,
                minimum size=10bp}]
  \path[use as bounding box] (0,-5) rectangle (395,5);
  \node[num] at (6,0) {1};
  \node[key] at (15,0) {Review stages};
  \node[num,fill=reviewdraft] at (99,0) {2};
  \node[key] at (108,0) {Draft (30 minutes)};
  \node[num] at (207,0) {3};
  \node[key] at (216,0) {Reply (3 hours)};
  \node[num] at (306,0) {4};
  \node[key] at (315,0) {Evidence (page 5)};
\end{tikzpicture}%

%% file: figures/catalex/decisions.tex
\catalexscreen{\includegraphics[width=395bp]{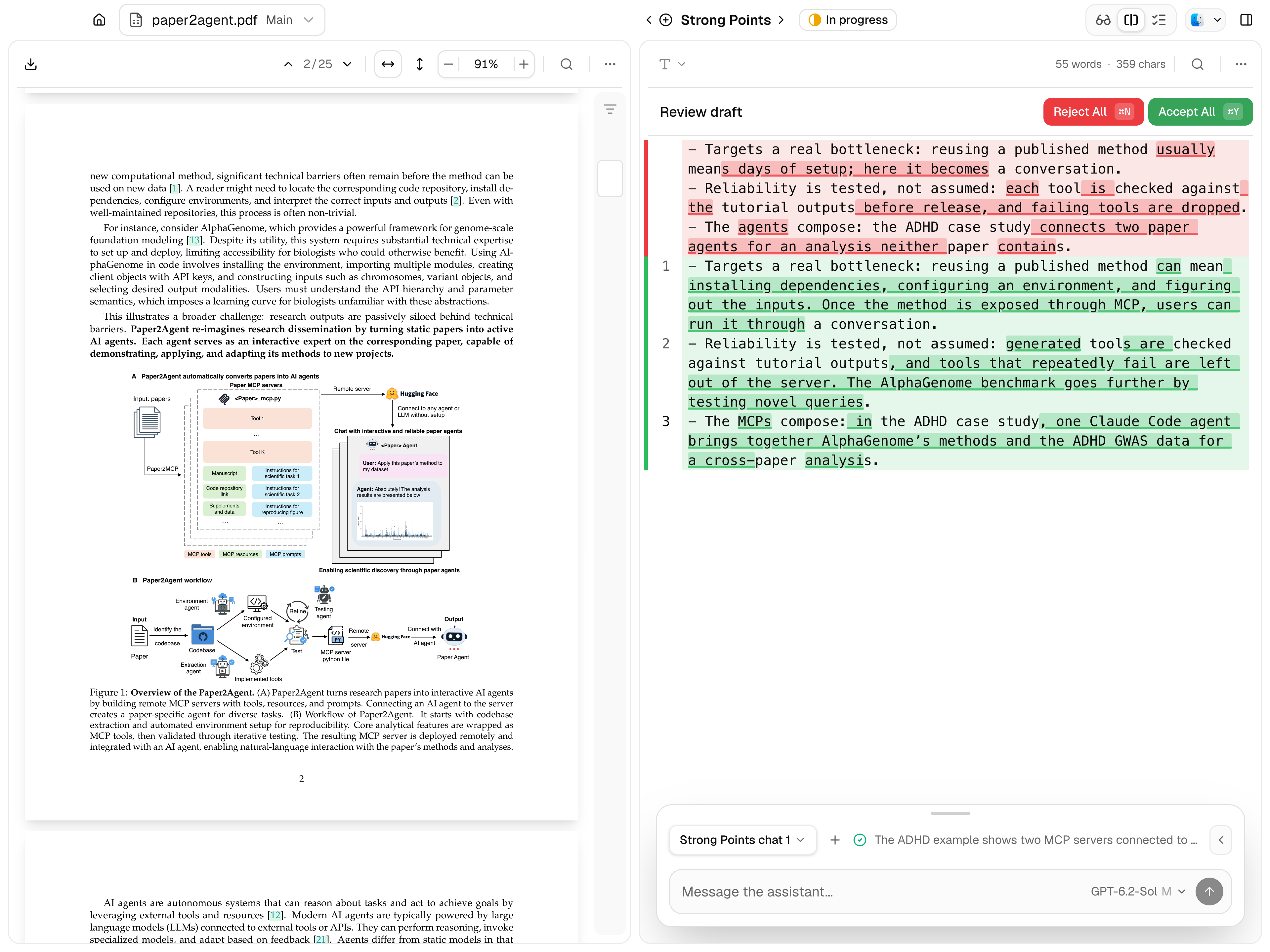}}{
  \draw[focus] (1047,94) rectangle (1267,131);
}
\par\vspace{3pt}
\catalexscreen{\includegraphics[width=395bp]{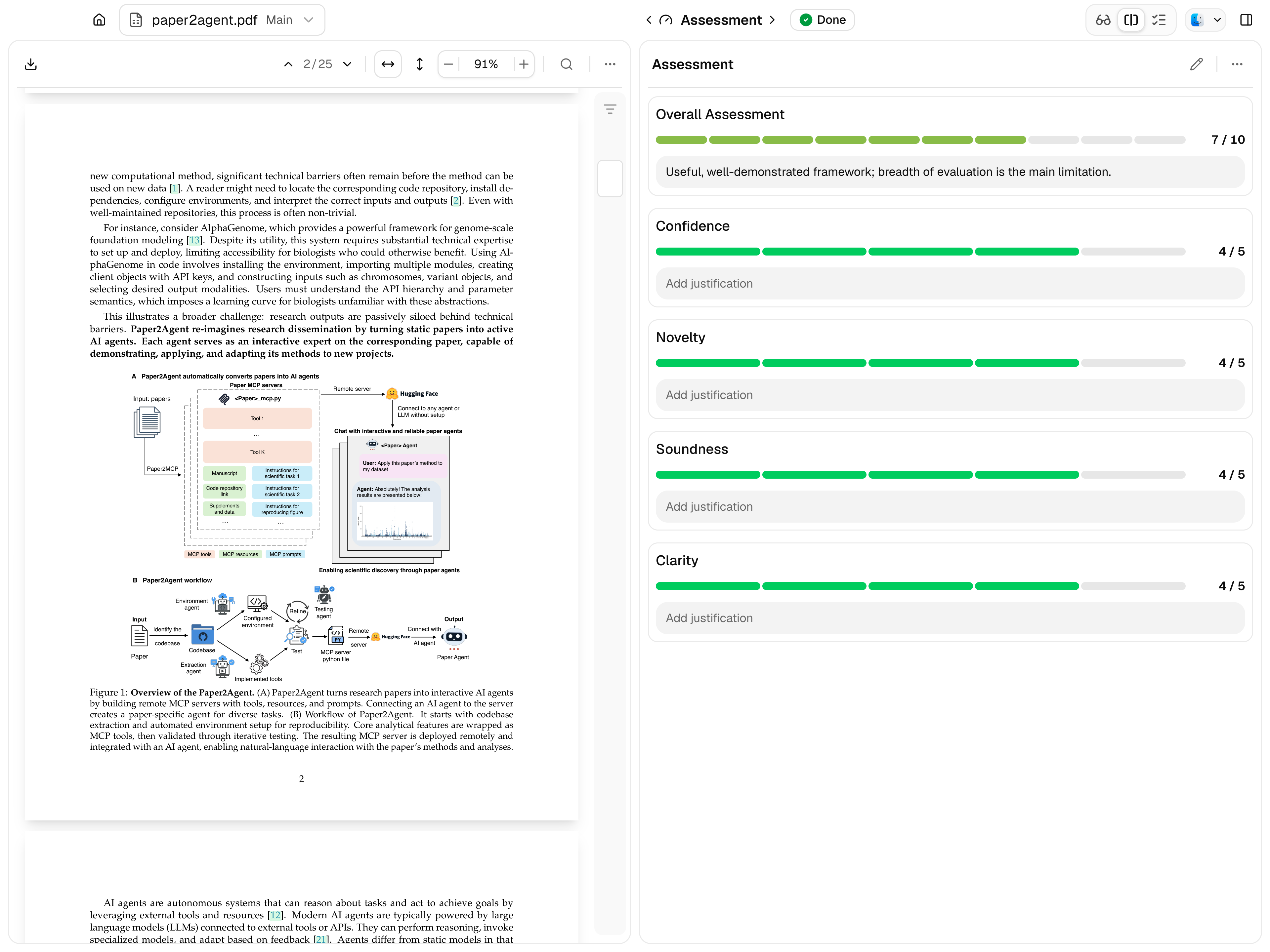}}{
  \draw[focus] (650,94) rectangle (1266,201);
}%

%% file: figures/catalex/trace.tex
\catalexscreen{\includegraphics[width=395bp]{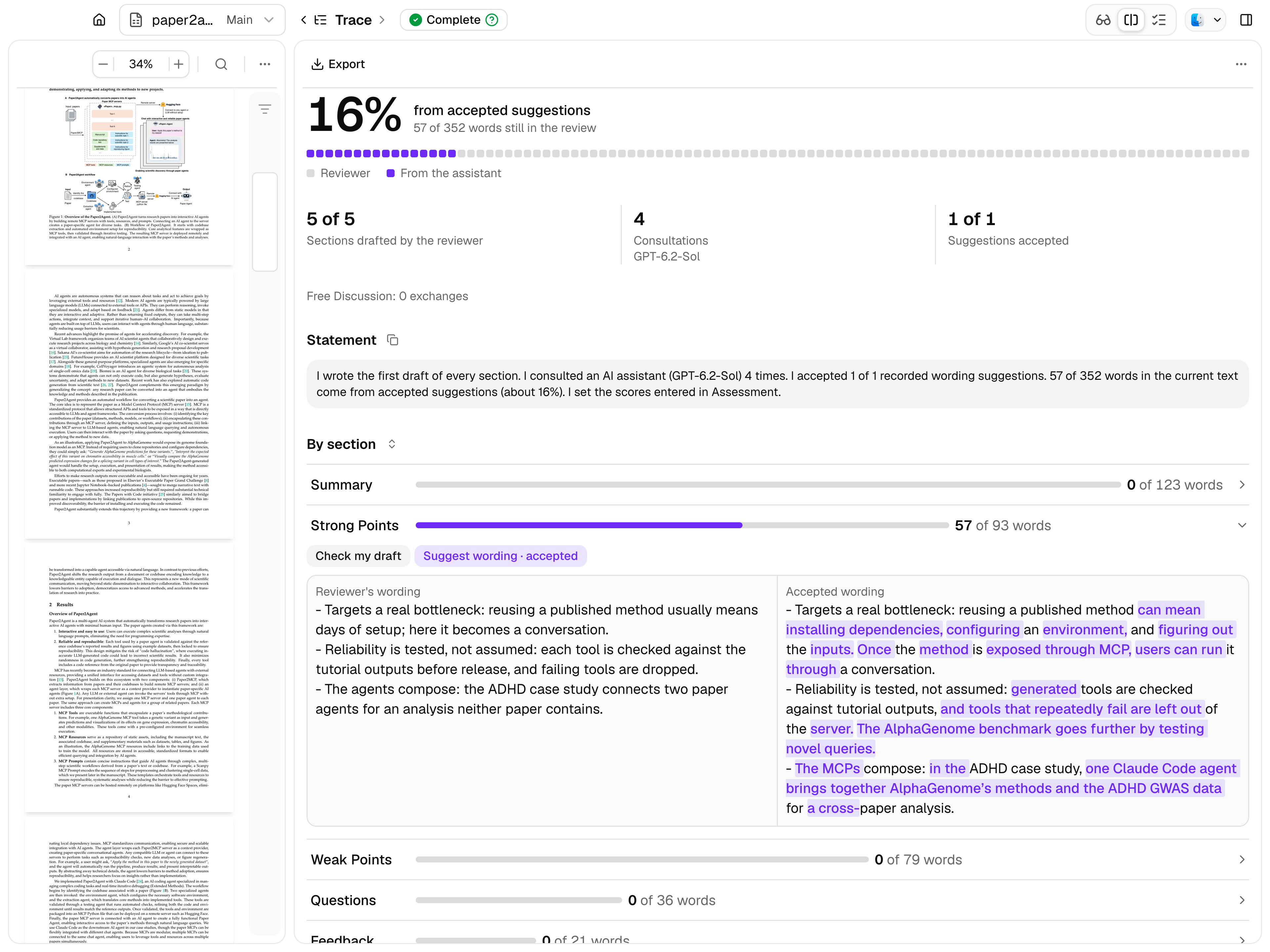}}{
  \draw[focus] (303,92) rectangle (612,140);
  \draw[focus] (1131,477) rectangle (1240,501);
  \draw[focus] (957,518) rectangle (1066,542);
}%